# Coordination-locked entanglement for wave attenuation and impact resistance

Yuchen Lu[1,2]†, Yimou Fu[1,2]†*, Jiahao Wang[1], Jinye Zhu[1], Hengkui Xiang[1], Guodong Nian[1], Zilong Han[1,2]*, Wei Yang[1], Shaoxing Qu[1]*

[1] Center for X-Mechanics, Department of Engineering Mechanics, and State Key Laboratory of Fluid Power and Mechatronic Systems, Zhejiang University, Hangzhou 310027, China

[2] Huanjiang Laboratory, Zhejiang University, Zhuji 311800, China

* Corresponding authors. Email: liaoliao825@zju.edu.cn (Y.F.); hanzilong@zju.edu.cn (Z.H.); squ@zju.edu.cn (S.Q.)

† These authors contributed equally to this work.

## Abstract

Impact protection requires soft materials that attenuate mechanical waves over a broad frequency range while maintaining protective performance under localized and repeated loading. In polymer networks, the molecular motions that dissipate energy can promote irreversible deformation and cyclic degradation, whereas constraints that preserve network integrity often limit these motions. Reconciling broadband dissipation with mechanical resilience remains a central challenge. Here we demonstrate that locking polymer-chain entanglements with a high density of coordination bonds fundamentally reshapes this trade-off. Dense coordination bonds confine entangled chains, restrict solvent mobility and amplify interchain friction. Locked entanglements suppress irreversible flow and chain pull-out, delocalize stress and enable recoil upon unloading. The resulting pseudoelastic hydrogel eliminates plastic yielding while exhibiting enhanced dynamic energy dissipation. Its loss factor, $\tan \delta$, remains above 0.5 from $10^1$ to $10^{13}$ Hz and reaches a maximum value exceeding 3. It combines broadband damping with resistance to penetration under both drop-weight and high-velocity projectile impacts. The hydrogel is also highly resilient, showing substantial shape recovery after deformation and retaining nearly unchanged protective performance during repeated impacts. This work opens a new avenue for designing high-performance soft materials for impact protection.

# Introduction

Vibration and impact are ubiquitous in engineering systems, spanning strain rates of approximately $10^0$–$10^9$ $s^{-1}$ [1–3]. When propagating mechanical waves and projectile impacts coexist in these environments, their interaction can cause damage exceeding the sum of their individual contributions [4]. Nevertheless, protective materials have traditionally been optimized separately for wave attenuation and penetration resistance, because the material attributes required for these two functions are difficult to reconcile [5]. Effective wave attenuation requires rapid dissipation of mechanical energy under transient impacts or cyclic vibrations. Penetration resistance, in contrast, demands not only substantial energy dissipation but also a favorable balance of modulus, strength, and toughness, together with sufficient suppression of excessive plastic flow to maintain structural integrity [6,7]. Segmented polymers such as polyurea are effective mechanical-wave attenuators, whereas woven aramid fabrics provide high penetration resistance at low areal density. When used as a standalone protective material, however, polyurea is susceptible to severe indentation and localized thinning under projectile impact, ultimately leading to perforation. Conversely, the porous architecture and relatively low out-of-plane stiffness of woven aramid fabrics limit their ability to attenuate transmitted waves and to reduce back-face deformation [8,9]. Polyurea–aramid composites can partially integrate these complementary functions. However, increasing the thickness of the polyurea layer beyond an optimal range can degrade both blast-wave mitigation and ballistic penetration resistance [9,10]. This nonmonotonic dependence on layer thickness reveals an architecture-controlled trade-off that constrains the simultaneous optimization of the two protective functions.

The architecture-dependent trade-off described above ultimately reflects intrinsic conflicts among the mechanical properties of polymer networks, including those between high modulus and high toughness [11,12], high modulus and high damping [13], high damping and high strength [7,13], and low hysteresis and high toughness [11,14–17]. These coupled conflicts severely undermine the use of polymer networks in high-performance protective materials subjected to combined wave and localized-impact loading. To partially mitigate these limitations, dissipative mechanisms have been engineered across multiple length scales, ranging from molecular interactions and network topology to mesoscale phase structures. Representative strategies include incorporating electrostatic interactions or dynamic hydrogen bonds [18,19], constructing microphase-separated or slide-ring networks [20,21], and enhancing polymer–solvent and interfacial friction in polymer–fluid composites [1,22]. Although these approaches can enhance energy dissipation, the weak interactions can also lead to creep, residual deformation, and ultimately a loss of structural integrity. Driving polymer networks into glassy states can improve load-bearing capacity, but often shifts deformation toward irreversible plasticity and markedly suppresses energy dissipation at high frequencies [7,23]. Physical entanglements provide a promising route to reconciling modulus and toughness. Conventional entanglements, however, act primarily as elastic constraints and dissipate substantial energy only if the network approaches fracture [14,15]. Even when entangled chains are densely compacted to amplify hysteresis at large strains, the associated dissipative mechanisms remain insufficient to activate in the small-strain regime, resulting in a low loss factor. At large strains, chain disentanglement can additionally trigger plastic flow, causing a rapid loss of load-bearing capacity and potentially catastrophic failure [12,24]. More fundamentally, entanglement-mediated dissipation is intrinsically rate-limited because it relies on slow chain sliding. In long-chain polyacrylamide (PAAm) hydrogels, for example, crack-tip toughening begins to diminish at stretch rates above approximately $10^{-2}$ $s^{-1}$ [25]. This rate limitation significantly reduces the contribution of entanglements to effective dissipation under dynamic loading. Simultaneously achieving broadband wave attenuation and resistance to impact-induced penetration consequently remains a central issue in protective-material design.

Sustained protection under repeated loading depends on retaining both load-bearing and energy-dissipation capacities. Many highly dissipative materials exhibit pronounced mechanical hysteresis through sacrificial mechanisms, whose activation often causes residual deformation, cyclic softening, and progressive performance degradation [11,26]. Reversible bonds have been introduced to enable recovery of the dissipative structures. However, bond rupture and exchange permit chain rearrangement, while rebinding to different partners changes network connectivity and can stabilize residual deformation [27,28]. Mechanical recovery therefore requires not only bond reassociation but also chain recoil and restoration of an effective load-bearing network. Reconstructing the damaged dissipative network typically takes minutes to hours[15], far exceeding the timescale of impact-energy dissipation. Molecular-scale reversibility alone does not guarantee stable macroscopic mechanical performance and energy-dissipation capacity under repeated impacts.

Here we demonstrate that reversible coordination regulates chain entanglements, yielding a coordination-locked highly entangled network (CL-HEN) that integrates wave attenuation, resistance to impact-induced perforation and mechanical resilience. Prepared without adding covalent crosslinkers, this $Ca^{2+}$-coordinated supramolecular network avoids restricting chain growth through permanent junctions and enables the formation of dense physical entanglements. Reversible coordination exchange and friction arising from constrained chain sliding dissipate mechanical energy, whereas coordination-locked entanglements suppress large-scale chain pull-out and disentanglement, redistribute localized stresses and preserve load-transfer pathways. We describe the resulting combination of energy dissipation, deformation recovery and cyclic mechanical stability as pseudoelastic dissipation. Under quasi-static loading, CL-HEN combines a fracture toughness of 10.1 kJ $m^{-2}$ with low hysteresis and sustains a compressive stress of 90.2 MPa at 95% compressive strain. Its loss factor remains above 0.5 across a frequency range of $10^{1}$–$10^{13}$ Hz and reaches a maximum value exceeding 3. Ball-drop tests and ultrasonic transmission measurements further demonstrate pronounced attenuation of mechanical waves. Under localized impact, a 1-mm-thick CL-HEN membrane resisted perforation by a projectile with an incident velocity of 190 m $s^{-1}$. Beyond single-impact resistance, CL-HEN exhibited high mechanical resilience under repeated high-strain-rate compression and drop-weight impacts, with negligible degradation in its mechanical and cushioning performance.

## Molecular mechanism of coordination-locked entanglements

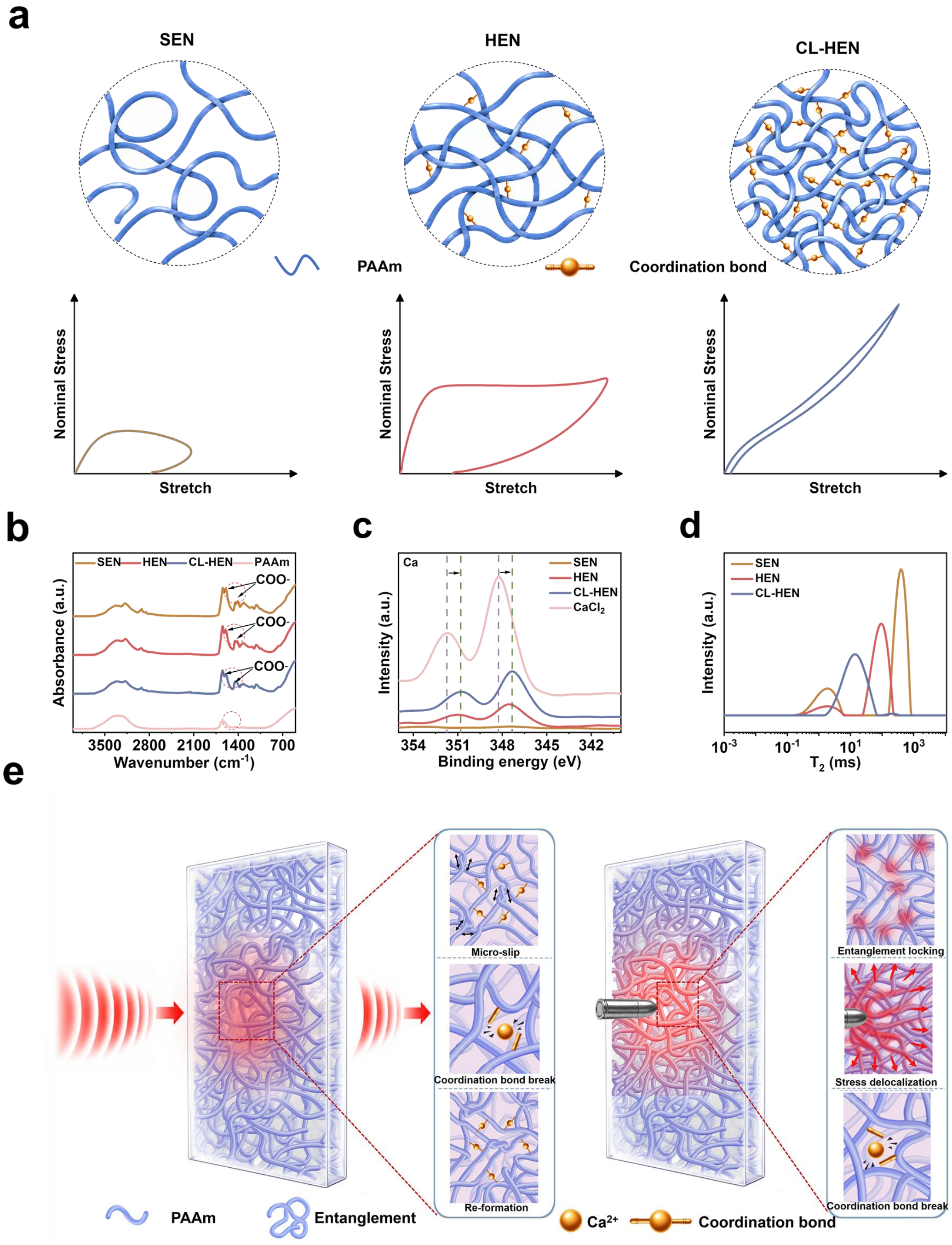

**Figure 1. Design and characterization of coordination-regulated entangled hydrogels. a,** Schematic illustrations of sparsely entangled networks (SEN), highly entangled networks (HEN) and coordination-locked highly entangled networks (CL-

HEN). **b,** FTIR spectra of SEN, HEN, CL-HEN and PAAm prepared at ambient temperature. **c,** High-resolution Ca 2p XPS spectra of SEN, HEN, CL-HEN and a $CaCl_2$ reference. **d,** Low-field NMR transverse relaxation time ($T_2$) distributions of SEN, HEN and CL-HEN. **e,** Proposed mechanisms underlying stress-wave attenuation, impact resistance and resilience in CL-HEN.

Using a high-temperature, one-pot synthesis without added covalent crosslinkers, we prepared sparsely entangled networks (SEN), highly entangled networks (HEN) and coordination-locked highly entangled networks (CL-HEN). The three networks had the same polymer volume fraction and were prepared with zero, intermediate and high $CaCl_2$ concentrations, respectively (Fig. 1a). This compositional series allowed us to examine network dynamics and topological constraints, and to realize the coupling of energy dissipation during loading with structural restoration upon unloading.

We first examined the chemical basis for coordination. Compared with PAAm prepared at ambient temperature, the networks synthesized at elevated temperature exhibited carboxylate-associated FTIR bands at approximately 1,600 and 1,420 $cm^{-1}$, corresponding to the asymmetric and symmetric stretching vibrations of $COO^-$, respectively [29]. These features support partial hydrolysis of amide groups during synthesis (Fig. 1b). In addition, the distinct peak at 288.1 eV observed in the C 1s XPS spectrum further supports the presence of carboxyl groups (Supplementary Fig. S1) [30]. The resulting carboxylate groups provide binding sites for $Ca^{2+}$, and amide carbonyl oxygen atoms may also participate in coordination. High-resolution Ca 2p XPS spectra revealed two peaks at 348.2 and 351.7 eV for the $CaCl_2$ reference, assigned to Ca $2p_{3/2}$ and Ca $2p_{1/2}$, respectively [31]. In HEN and CL-HEN, the corresponding peaks shifted to approximately 346.7 and 350.2 eV (Fig. 1c). These shifts indicate a change in the local chemical environment of calcium, consistent with $Ca^{2+}$ coordination to oxygen-containing groups within the networks.

Low-field NMR relaxometry further revealed changes in water dynamics within the networks (Fig. 1d and Supplementary Fig. S2). The short-$T_2$ component was linked to more strongly restricted water, whereas the long-$T_2$ component primarily reflected relatively mobile water [32]. SEN and HEN each exhibited two resolvable transverse relaxation peaks. With increasing $CaCl_2$ content, the dominant long-$T_2$ peak progressively shifted towards shorter relaxation times. CL-HEN exhibited a single dominant peak centered at 14 ms, compared with the 391 ms long-$T_2$ peak in SEN. We propose that coupled ion hydration and polymer coordination underlie this evolution. Ion hydration modifies the local motion and the exchange environment of water, while $Ca^{2+}$ coordination to oxygen-containing groups on the polymer chains further couples the dynamics of surrounding water to those of the network segments. The shift towards shorter $T_2$, as well as the emergence of a single dominant peak, is consistent with the stronger constraints on relatively mobile water and increasing overlap between the relaxation components. These constraints may weaken the plasticizing effect of water and reduce the effective free space available for segmental rearrangement [33], thereby strengthening interchain interactions and providing an additional contribution to sliding friction.

Based on these results, we propose a new mechanism in which coordination-locked entanglements, bond dissociation and constrained water dynamics jointly regulate the mechanical responses (Fig. 1e). Under stress-wave excitation, constrained chain sliding dissipates mechanical energy through friction, while coordination interactions and restricted water mobility enhance frictional resistance. Force-induced dissociation of coordination bonds provides an additional dissipation pathway that further contributes to stress-wave attenuation. Under high-velocity projectile impact, the dense entanglement network redistributes the localized load across surrounding chains. Coordination locking suppresses disentanglement and irreversible chain pull-out, thereby preserving load-transfer pathways during dissipative sliding. The retained topological constraints support chain recoil after unloading, while subsequent re-formation of coordination bonds restores local connectivity. This coupling of micro-sliding-mediated dissipation, resistance to disentanglement and reversible network reorganization enables the combination of wave attenuation, impact resistance and resilience in CL-HEN.

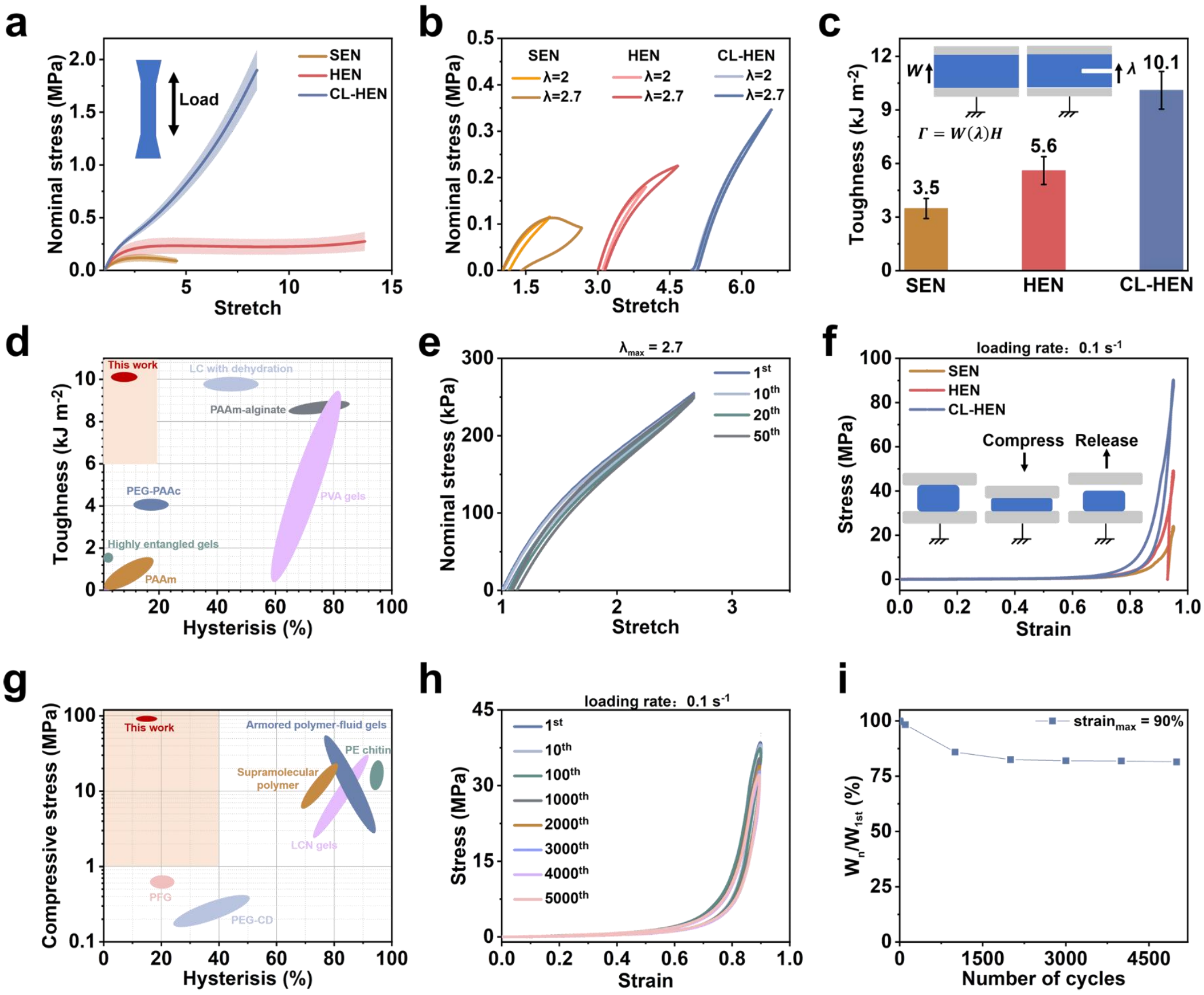

**Figure 2. Quasi-static mechanical properties of coordination-regulated entangled hydrogels.** **a,** Nominal tensile stress–stretch curves of SEN, HEN and CL-HEN. **b,** Tensile loading–unloading curves of three hydrogels at maximum stretch ratios of 2 and 2.7. **c,** Fracture toughness of SEN, HEN and CL-HEN measured using pure-shear tests. **d,** Comparison of fracture toughness and hysteresis ratio between CL-HEN and reported materials. Hysteresis ratios were evaluated at a maximum stretch ratio of 6. **e,**

Representative tensile loading–unloading curves of CL-HEN during 50 cycles at a maximum stretch ratio of 2.7, showing the 1st, 10th, 20th and 50th cycles. **f,** Compressive loading–unloading curves of SEN, HEN and CL-HEN up to a maximum compressive strain of 95%. **g,** Comparison of compressive stress and hysteresis ratio between CL-HEN and reported materials. **h,** Representative compressive loading–unloading curves of CL-HEN during 5,000 cycles at a maximum compressive strain of 90%, showing the 1st, 10th, 100th, 1,000th, 2,000th, 3,000th, 4,000th and 5,000th cycles. **i,** Evolution of the normalized energy metric $W_n/W_{1st}$ during cyclic compression at a maximum strain of 90%. The dissipated energy density in cycle n, $W_n$, was calculated as the area enclosed by the loading–unloading loop and normalized by its value in the first cycle, $W_{1st}$.

## Quasi-static mechanical behavior

To examine how coordination-regulated entanglements influence load-bearing capacity and resilience, we characterized the tensile and compressive responses of SEN, HEN and CL-HEN at a low strain rate of 0.1 $s^{-1}$. As the $CaCl_2$ content increased, the tensile response evolved from softening at low stress (SEN), through an extended stress plateau (HEN), to sustained strain hardening (CL-HEN), as shown in Fig. 2a. SEN exhibited a tensile strength of approximately 0.12 MPa and a rupture stretch ratio of approximately 4.5, indicating limited load-bearing capacity at large deformations. HEN reached a rupture stretch ratio of approximately 14, but its nominal stress declined slightly after the initial rise and subsequently remained nearly constant. Its greater extensibility was not accompanied by a substantial increase in load-bearing capacity. Both SEN and HEN exhibited pronounced yielding behavior induced by disentanglement, and similar yielding was reported in other highly entangled gels [12,34]. By contrast, CL-HEN exhibited sustained strain hardening until fracture, resulting in a tensile strength of approximately 1.8 MPa. We attribute this transition to coordination constraints that suppress disentanglement and sustain effective load transfer during large deformation.

Loading–unloading tests further distinguished the reversibility of these networks (Fig. 2b and Supplementary Fig. S3). At maximum stretch ratios of 2 and 2.7, SEN exhibited pronounced hysteresis and residual deformation, and HEN retained a discernible separation between its loading and unloading paths. The corresponding curves for CL-HEN nearly overlapped, with hysteresis ratios below 5%. As the deformation amplitudes increased, HEN exhibited increasingly pronounced hysteresis and greater residual strain, the latter approaching 100% at a maximum stretch ratio of 8 (Supplementary Fig. S3a). By contrast, CL-HEN maintained its strain-hardening response up to fracture and exhibited significantly less hysteresis than HEN. Its residual strain remained below 25%, indicating substantial recovery of the imposed elongation upon unloading (Supplementary Fig. S3b). These observations are consistent with coordination locking that allows local chain sliding and coordination rearrangement to dissipate energy while suppressing the loss of topological constraints through disentanglement, thereby preserving the structural conditions for chain recoil upon unloading.

Improved deformation reversibility was also accompanied by greater resistance to fracture. Pure-shear tests yielded fracture toughness values of 3.5 ± 0.56, 5.6 ± 0.78 and 10.1 ± 1.06 kJ $m^{-2}$ for SEN, HEN and CL-HEN, respectively, with the value for CL-HEN approximately 2.9 times that for SEN and 1.8 times that for HEN (Fig. 2c). Benchmarking against reported materials [11,12,15,35,36], by means of hysteresis ratios evaluated at a common maximum stretch ratio of 6, highlighted the combination of high fracture toughness and low hysteresis in CL-HEN (Fig. 2d). These results demonstrate a mechanism in which coordination locking preserves entanglement constraints that facilitate load transfer and stress redistribution. Near the crack tip, large local deformations activate additional chain sliding and coordination-bond dissociation, enabling substantially localized energy dissipation during crack propagation while the bulk network remains largely recoverable.

Repeated loading–unloading tests further demonstrated the cyclic stability of CL-HEN. At a maximum tensile stretch ratio of approximately 2.7, the curves for the 1st, 10th, 20th and 50th cycles largely overlapped, with little residual deformation after unloading (Fig. 2e). Similar stress–stretch responses and substantial shape recovery were maintained over 50 cycles at maximum stretch ratios of 3, 4 and 5 (Supplementary Fig. S4). The normalized energy metric, $W/W_{1st}$, approached a plateau after initial conditioning and remained at approximately 84–93% after 50 cycles (Supplementary Fig. S4). These results demonstrate that CL-HEN maintains stable cyclic responses across the tested stretch amplitudes, suggesting limited cumulative disentanglement and preservation of effective load-bearing constraints during cycling.

Cushioning applications require materials that can sustain large compressive strains while maintaining sufficient load-bearing capacity. However, simultaneously achieving extreme compressibility, ultra-high compressive strength, and rapid recovery remains a major challenge for supramolecular polymer networks [23]. As shown in Fig. 2f, all three hydrogels exhibited pronounced nonlinear hardening at high compressive strains, with CL-HEN sustaining the highest stress. At a compressive strain of 95%, its stress reached 90.2 ± 3.8 MPa, approximately 3.9 times that of SEN (22.9 ± 1.2 MPa), while its hysteresis ratio remained at approximately 15% and its residual compressive deformation was negligible. In contrast, both SEN and HEN exhibited residual strain exceeding 90%, with almost no shape recovery. A comparison of compressive stress and hysteresis with those of materials reported in the literature justifies that CL-HEN combines high load-bearing capacity with low hysteresis [1,13,21,37–39] (Fig. 2g). Extended cyclic compression tests also demonstrated the resilience of CL-HEN. At a maximum compressive strain of 90%, CL-HEN retained nearly unchanged stress–strain responses and returned close to its initial configuration after unloading (Fig. 2h). The normalized energy metric, $W_n/W_{1st,}$ decreased gradually to approximately 80% after 5,000 cycles (Fig. 2i).

These results establish recoverable bulk deformation and cyclic stability alongside high fracture toughness. In this work, pseudoelastic dissipation denotes substantial, repeatable energy dissipation accompanied by near-complete strain recovery and a largely preserved cyclic mechanical response. We next examine dynamic energy dissipation and impact resilience in CL-HEN.

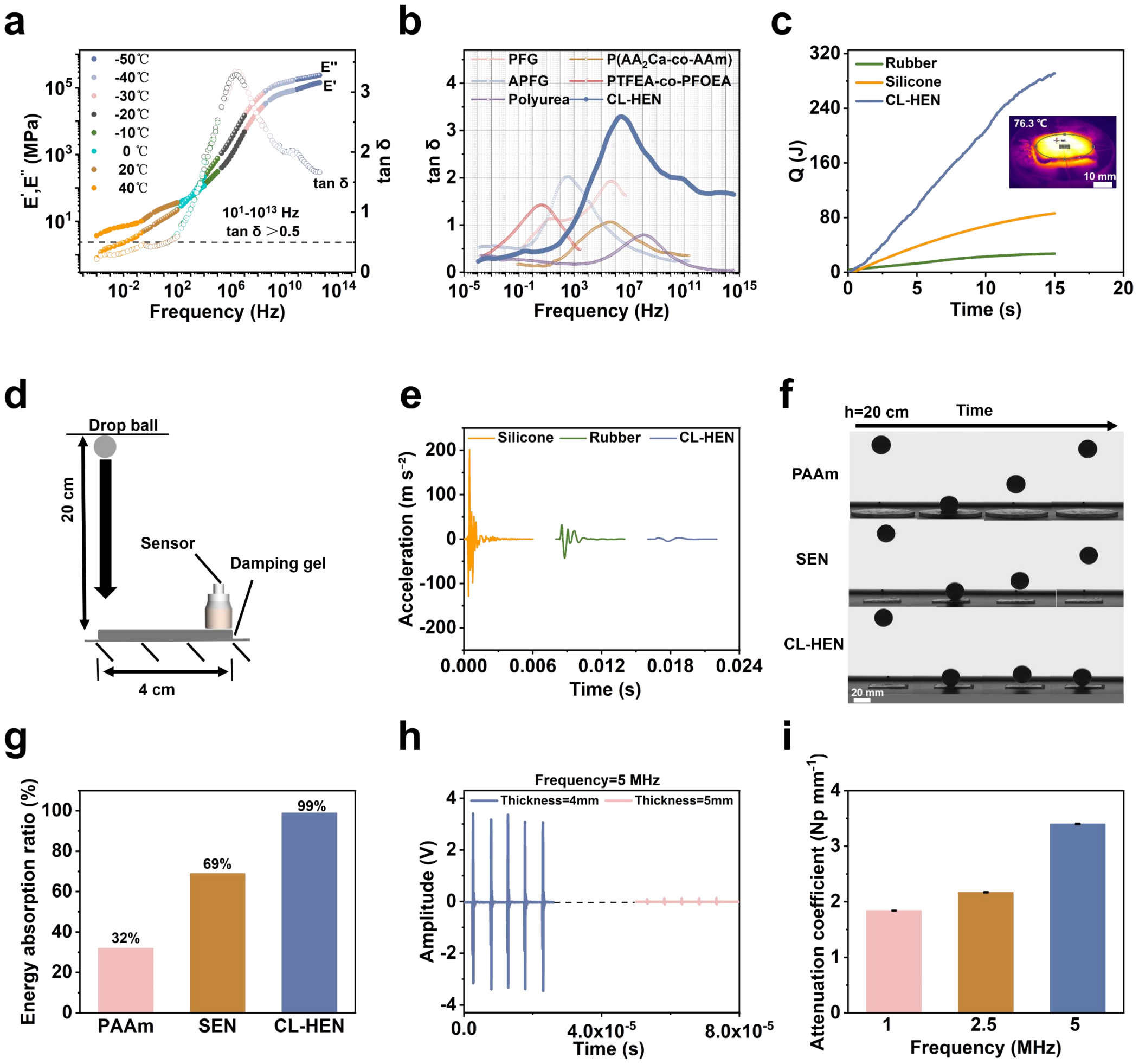

**Figure 3. Damping and wave attenuation.** **a,** Master curves of CL-HEN constructed using time–temperature superposition (TTS). **b,** Comparison of the loss factor curves of CL-HEN and damping materials reported in the literature. **c,** Ultrasound-induced heating of CL-HEN, silicone and rubber. Inset, infrared thermal image of CL-HEN during ultrasonic excitation. **d,** Schematic of the ball-drop vibration test. **e,** Acceleration–time traces of CL-HEN, silicone and rubber under ball-drop excitation. **f,** High-speed image sequences of steel-ball rebound on PAAm, SEN and CL-HEN hydrogels. **g,** Apparent energy absorption fractions of PAAm, SEN and CL-HEN calculated from the drop and rebound heights. **h,** Ultrasonic signals transmitted through 4- and 5-mm-thick CL-HEN samples at 5 MHz. **i,** Acoustic attenuation coefficients of CL-HEN at 1, 2.5 and 5 MHz.

# Damping and wave attenuation performance

Dynamic mechanical data of CL-HEN collected at different temperatures were shifted to a common reference temperature using time–temperature superposition (TTS) [40], yielding master curves as a function of reduced frequency (Fig. 3a). The horizontal shift factors used to construct the master curves were well described by the Williams–Landel–Ferry (WLF) equation over the investigated temperature range (Supplementary Fig. S5). The loss factor, $\tan \delta$, is defined as the ratio of the loss modulus to the storage modulus and characterizes the relative viscous and elastic contributions under oscillatory loading. The master curve showed that $\tan \delta$ reached a maximum of approximately 3.3 and remained above 0.5 over a frequency range of $10^1$–$10^{13}$ Hz, indicating a damping bandwidth spanning 12 decades [1,41,42]. Compared with the literature-reported materials summarized in Fig. 3b, CL-HEN exhibited both a higher peak $\tan \delta$ and a broader damping bandwidth [1,13,43–45], achieving strong damping with exceptionally broad frequency coverage.

Utilizing ultrasonic excitation with a center frequency of 28 kHz, we estimated the cumulative heat generated from the measured temperature rise to assess dynamic energy dissipation (Fig. 3c, Supplementary Fig. S6 and Supplementary Video S1). The accumulated heat energy in CL-HEN increased throughout excitation, reached approximately 290 J within 15 s and substantially surpassed the corresponding values for the commercial silicone and rubber dampers. Infrared thermography recorded a local surface temperature of 76.3 °C. This substantial temperature rise indicates that CL-HEN dissipates ultrasound-induced mechanical waves through acoustic-to-thermal conversion.

Ball-drop tests were used to compare the attenuation of impact-generated vibrations. A steel ball was dropped from a height of 20 cm onto a fixed impact site, and the acceleration response was recorded at a receiver positioned 4 cm away. All specimens had identical dimensions and were tested under the same boundary conditions (Fig. 3d). The maximum absolute acceleration recorded for CL-HEN was approximately 89% lower than that for rubber and 97.5% lower than that for silicone. Beyond reducing the peak response, CL-HEN markedly suppressed the rapid, high-frequency oscillations visible in the time-domain signal, and produced a smoother transmitted waveform with low-amplitude, slowly varying fluctuations (Fig. 3e). These results indicate that CL-HEN attenuated both the initial transmitted pulse and the subsequent structural vibration more effectively than the reference elastomers.

High-speed imaging of ball rebound revealed differences in mechanical energy return among the networks (Fig. 3f and Supplementary Video S2). Following release from a height of 20 cm, the steel ball rebounded appreciably from conventional PAAm and SEN, whereas rebound from CL-HEN was strongly suppressed. The apparent energy absorption fractions, estimated from the drop and rebound heights, were 32%, 69% and 99% for PAAm, SEN and CL-HEN, respectively (Fig. 3g). CL-HEN therefore markedly reduced the mechanical energy returned to the ball through rebound. These differences reflect the distinct energy storage and dissipation mechanisms of the networks. The covalently crosslinked PAAm network stores elastic energy during loading and releases it on unloading, producing a pronounced rebound. Although SEN permits interchain sliding, its limited topological constraints restrict sustained interchain frictional dissipation. In CL-HEN, coordination locking suppresses disentanglement and maintains chain contacts during sliding, sustaining frictional dissipation and reducing rebound.

Ultrasonic transmission measurements at 5 MHz showed that increasing the CL-HEN sample thickness from 4 to 5 mm reduced the transmitted signal amplitude by approximately 96.7% (Fig. 3h). The acoustic attenuation coefficients increased with frequency, reaching approximately 1.8, 2.2 and 3.4 Np $mm^{-1}$ at 1, 2.5 and 5 MHz, respectively (Fig. 3i). These values significantly exceeded those reported for polyurea, a benchmark polymer for blast mitigation [46]. The transmission measurements provide direct experimental evidence of stress-wave attenuation in the megahertz range, complementing the broadband damping inferred from the TTS master curves.

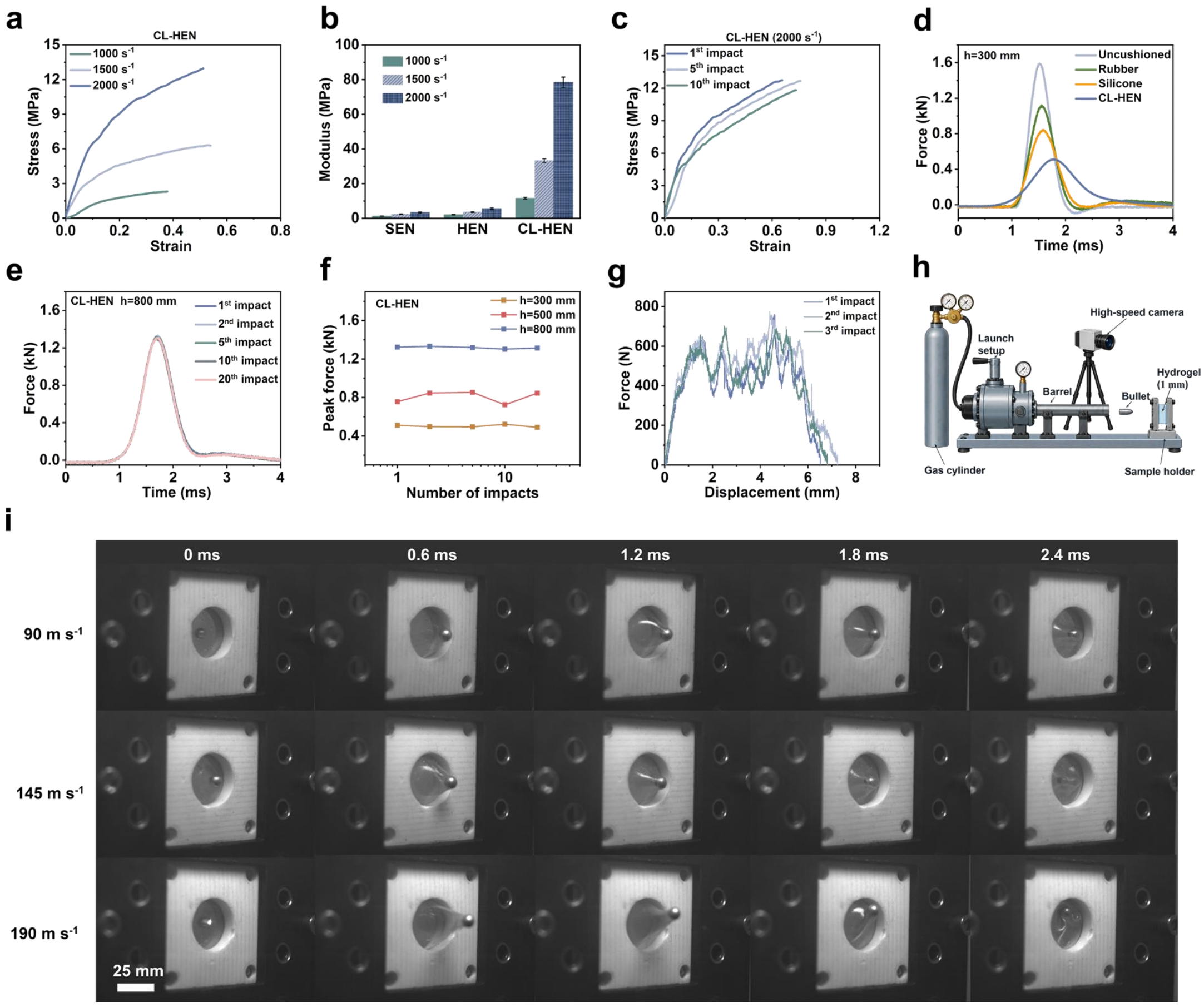

**Figure 4. Impact and penetration performance. a,** Compressive stress–strain curves of CL-HEN measured via a split Hopkinson pressure bar (SHPB) at strain rates of 1,000, 1,500 and 2,000 $s^{-1}$. **b,** Dynamic compressive moduli of SEN, HEN and CL-HEN at the above-mentioned three strain rates. **c,** Stress–strain curves of CL-HEN during the 1st, 5th and 10th SHPB impacts at 2,000 $s^{-1}$. **d,** Force–time curves recorded at a fixed backing for CL-HEN, rubber, silicone and an uncushioned control at a drop height of 300 mm. **e,** Backing force–time curves for CL-HEN during the 1st, 2nd, 5th, 10th and 20th impacts at a drop height of 800 mm. **f,** Peak backing force as a function of impact number for CL-HEN at drop heights of 300, 500 and 800 mm. **g,** Force–displacement curves of CL-HEN during three successive drop-weight impacts with an unsupported rear surface. A 19.3 kg drop weight with a 25.4-mm-diameter head was released from a height of 0.7 m onto specimens measuring 100 mm × 100 mm × 1 mm. **h,** Schematic of the pneumatic projectile impact setup. **i,** High-speed images of projectile impact on 1-mm-thick CL-HEN hydrogels at incident velocities of 90, 145 and 190 m $s^{-1}$.

## Impact protection and penetration resistance

Materials for impact protection must withstand high-strain-rate deformation while retaining their load-bearing capacity under repeated impacts. We characterized the dynamic compressive responses of SEN, HEN and CL-HEN using a split Hopkinson pressure bar (SHPB). Each specimen was placed between the incident and transmission bars, and its stress–strain response was calculated from the recorded incident, reflected and transmitted strain pulses (Supplementary Fig. S8). At strain rates of 1,000, 1,500 and 2,000 $s^{-1}$, all three networks exhibited rate-dependent strengthening, with higher stresses at a given strain as the strain rate increased. CL-HEN consistently exhibited the highest stresses at matched strains and strain rates (Fig. 4a and Supplementary Figs. S9 and S10). At 2,000 $s^{-1}$, the maximum stress for CL-HEN within the tested strain range reached approximately 13 MPa. Its dynamic compressive modulus increased from approximately 12 MPa at 1,000 $s^{-1}$ to 33 MPa at 1,500 $s^{-1}$ and 78 MPa at 2,000 $s^{-1}$, substantially exceeding those of SEN and HEN at each rate (Fig. 4b). CL-HEN exhibited much stronger strain-rate-induced stiffening and strengthening: its modulus and compressive stress increased sharply over the tested strain-rate range, whereas the corresponding increases in SEN and HEN were considerably smaller (Supplementary Fig. S10).

To assess the cyclic stability of CL-HEN’s pseudoelastic response under dynamic loading, we subjected it to repeated high-strain-rate impacts. At 2,000 $s^{-1}$, the first, fifth and tenth impacts produced similar nonlinear stress–strain profiles. By the tenth impact, the peak stress and modulus had decreased by only 5.6% and 7.5%, respectively, relative to the first impact (Fig. 4c and Supplementary Fig. S11). SEN and HEN, however, softened substantially after the first impact. During the second impact, their peak stresses decreased by 95.4% and 80%, respectively, and their moduli decreased by 82.4% and 75% (Supplementary Fig. S11). In SEN and HEN, excessive chain sliding can release entanglements and reduce the number of chains that transmit load during subsequent impacts. In CL-HEN, coordination locking allows chain sliding to dissipate energy while preserving the entanglement constraints needed for repeated load bearing.

We next measured the impact force transmitted to a fixed backing in drop-weight tests using cushioning layers of identical thickness (1 mm). At a drop height of 300 mm, the peak backing force was approximately 1.6 kN without a cushioning layer and 0.5 kN with CL-HEN, corresponding to a reduction of about 69% (Fig. 4d). CL-HEN also produced a broader force pulse, spreading the transmitted load over a longer duration. At drop heights of 500 and 800 mm, the peak backing forces with CL-HEN were approximately 0.75 and 1.3 kN, respectively, compared with approximately 2.1 and 2.6 kN without cushioning (Supplementary Fig. S12). These values correspond to reductions in backing forces of approximately 64% and 50%. CL-HEN produced lower peak backing forces than the tested commercial materials at all three drop heights.

Repeated drop-weight tests showed that this cushioning response was maintained. At a drop height of 800 mm, the force–time curves from the first through the twentieth impacts closely overlapped, with peak forces remaining at 1.3 kN (Fig. 4e). At 300 and 500 mm, the curves likewise retained similar pulse profiles, with peak forces near 0.5 kN and within approximately 0.7–0.85 kN, respectively (Supplementary Fig. S13). At each height, the peak force showed no progressive increase over twenty impacts (Fig. 4f). CL-HEN therefore continued to reduce the load transmitted to the backing after repeated impacts, a requirement for reusable cushioning materials.

To examine resistance to local penetration without rear support, we impacted CL-HEN specimens measuring 100 mm × 100 mm × 1 mm with a 19.3 kg drop weight released from a height of 0.7 m. The impactor head had a diameter of 25.4 mm, and the rear surface of the specimen remained free. The resisting force rose rapidly upon contact and then averaged approximately 600 N over displacements of about 1–6 mm (Fig. 4g). Three successive impacts produced comparable force levels and overall force–displacement profiles, with no perforation in any test. Photographs taken after each impact showed that the specimen retained its overall sheet geometry and that the impact region remained continuous, without visible holes (Supplementary Fig. S14).

We further tested the 1-mm-thick CL-HEN under high-velocity projectile impact using a pneumatic launcher. The specimen was clamped around its edges, with the impact region unsupported from behind, and its deformation was recorded by high-speed imaging (Fig. 4h). No perforation occurred at incident velocities of 90, 145 or 190 m $s^{-1}$ (Fig. 4i and Supplementary Video S3), indicating even higher resistance to perforation than that reported for polyurea–Kevlar composites with the same areal density [10]. Upon contact, the projectile produced a local out-of-plane bulge that drew the surrounding membrane into deformation. The bulge subsequently retracted. Even at the highest tested velocity of 190 m $s^{-1}$, the impact region remained continuous, and no obvious macroscopic residual deformation was observed after impact (Supplementary Fig. S15). These observations show that CL-HEN combines resistance to perforation by high-velocity projectiles with mechanical resilience.

## Conclusion

In summary, we demonstrate that coordination-locked entanglements avoid the embrittlement that permanent covalent crosslinks can induce while imparting pseudoelastic dissipation to a single-network hydrogel. By sustaining high local densities of ionic coordination bonds and polymer chains throughout deformation, this architecture simultaneously increases modulus, strength and toughness. Furthermore, coordination-locked entanglements enable the polymer network to dissipate substantial energy across deformation scales. At small strains, dense coordination confines the motion of entangled chains and restricts solvent mobility, amplifying interchain friction and markedly enhancing damping across a broad frequency range. At larger strains, dense entanglements transfer load among neighboring chains and delocalize stress, spreading energy dissipation over a larger volume. Under high-strain-rate loading, the network stiffens sharply and sustains higher stresses, while coordination bonds rapidly dissociate to dissipate energy. The locked entanglements preserve the load-bearing network that provides the restoring force for recoil upon unloading. Coordination-locked entanglement therefore establishes a molecular design principle for coupling dissipative chain motion with topological integrity, offering a promising route to design resilient soft materials that combine broadband wave attenuation with resistance to projectile impact.

# Materials

Acrylamide (AAm, C2204091), 2-hydroxy-4'-(2-hydroxyethoxy)-2-methylpropiophenone (Irgacure 2959 photoinitiator, H137984), and calcium chloride ($CaCl_2$, C399247) were purchased from Shanghai Aladdin Biochemical Technology Co., Ltd. All chemicals were used as received without further purification.

# Methods

## Preparation of hydrogels

5 g of acrylamide (AAm) monomer and 0.25 mL of Irgacure 2959 photoinitiator solution (0.1 mol $L^{-1}$) were dissolved in 6.54 mL of solvent medium (0, 0.93, and 2.11 mol $L^{-1}$ $CaCl_2$ solutions, respectively) at 80 °C. After thorough stirring and degassing, the precursor mixture was poured into a glass mold and polymerized in a UV curing chamber for 3 hours, yielding the SEN, HEN, and CL-HEN hydrogels, respectively.

## Fourier transform infrared spectroscopy (FTIR)

FTIR spectra were recorded using a Thermo Fisher Nicolet iS20 spectrometer in the wave number range of 400–4000 $cm^{-1}$. The spectra were acquired at room temperature with 32 scans and a resolution of 4 $cm^{-1}$.

## X-ray photoelectron spectroscopy (XPS)

XPS measurements were performed using a Thermo Scientific K-Alpha XPS system. For powder samples, an appropriate amount of material was pressed into a pellet and mounted on the sample stage. For hydrogel samples, specimens were dried, cut to 5 mm × 5 mm, and subsequently mounted.

Samples were transferred to the analysis chamber once the preparation chamber pressure dropped below $2.0 \times 10^{-7}$ mbar. The analysis was conducted with a spot size of 400 μm, an operating voltage of 12 kV, and a filament current of 6 mA. Survey spectra were collected at a pass energy of 150 eV with a 1 eV step size, while high-resolution spectra were recorded at a pass energy of 50 eV with a 0.1 eV step size.

## Low-field nuclear magnetic resonance (LF-NMR)

The transverse relaxation time ($T_2$) of the hydrogels was measured using a MesoMR23-060H-I NMR analyzer (magnetic field strength of 0.25 T, operating frequency of 12 MHz) at 25 °C. Measurements were based on the Carr-Purcell-Meiboom-Gill (CPMG) pulse sequence. The testing parameters were set as follows: 90° pulse width of 12 μs, 180° pulse width of 24 μs, and a pulse interval (echo time) of 200 μs. Echo amplitudes were recorded at every other echo, yielding a total of 20,000 data points, with a repetition time of 3 s. The proton spin-spin relaxation times $T_2$ and the correlation times $\tau_c$ can be linked through the Bloembergen–Purcell–Pound equation:

$$1/T_2 = C/2\left(3\tau_c + 5\tau_c/\left(1+\omega_0^2\tau_c^2\right) + 2\tau_c/\left(1+4\omega_0^2\tau_c^2\right)\right) \tag{1}$$

where $C$ is the kinematic constant for water with a value of $C = 5.33 \times 10^9\ \mathrm{s}^{-2}$ and $\omega_0$ is the Larmor angular frequency.

## Tensile tests

Tensile tests were performed using an Instron 5965 universal testing machine at an ambient temperature of 25 ℃. Dumbbell-shaped specimens (gauge dimensions: 15 mm × 2 mm × 2 mm) were tested at a constant strain rate of 0.1 $\mathrm{s}^{-1}$.

## Fracture toughness measurements

The fracture toughness of the hydrogels was determined using pure shear tests based on the Rivlin-Thomas method. Two groups of pure shear hydrogel specimens with identical dimensions were prepared: one group was left intact, while the other was pre-cut with a 10 mm notch at the edge. Both groups were stretched to failure, and their stress–stretch curves were recorded. The strain energy density ($W$) was calculated by integrating the stress–stretch curve of the unnotched specimen. The critical stretch ratio ($\lambda_c$) at fracture for the notched specimen was recorded, and the energy release rate, representing the fracture toughness ($\Gamma$), was calculated according to the standard formula $\Gamma = W(\lambda_c) \cdot H$ (where $H$ is the initial height of the specimen).

## Compression tests

Compression tests were performed using an Instron E3000 on cylindrical specimens (radius of 6 mm, height of 10 mm) at different rates. At least three replicate specimens were tested for each experimental group.

## Dynamic mechanical analysis (DMA)

Dynamic mechanical properties were measured using a Q800 dynamic mechanical analyzer. Rectangular hydrogel specimens (15 mm × 10 mm × 2 mm) were secured in tensile grips. The measurements were conducted in frequency sweep mode over a range of 0.01 to 100 Hz at a constant oscillation amplitude of 50 μm.

## Ultrasonic excitation experiment

The damping gel was positioned on an ultrasonic platform, and an acoustic couplant was applied at the interface to improve acoustic coupling and minimize interfacial air gaps. The specimen was continuously excited at a fixed frequency for 15 s, during which the real-time temperature evolution was monitored utilizing an infrared thermal imaging camera. Finally, the total dissipated energy was calculated from the temperature variation based on the thermodynamic heat conversion equation.

## Ball-drop vibration sensing

Damping material specimens with identical dimensions (40 mm × 30 mm × 2 mm) were positioned on a rigid platform. A drop ball was freely released from a fixed height to impact the far-left edge of the specimen. A sensor mounted on the damping material 4 cm to the right of the impact point simultaneously recorded the vibration signals propagating through the sample.

## Ball-drop tests

A steel ball (diameter of 25 mm, mass of 63 g) was freely released from a height of 20 cm, and the dynamic impact process was recorded using a high-speed camera. The energy dissipated by the hydrogel was calculated from the difference between the initial drop height and the rebound height of the steel ball, with air resistance neglected.

## Acoustic attenuation measurements

The acoustic attenuation coefficients of the hydrogels were measured at 1, 2.5 and 5 MHz using a one-way through-transmission method. Cylindrical hydrogel specimens with a diameter of 12 mm and thicknesses of 4 and 5 mm were tested. A thin layer of coupling agent was uniformly applied at the hydrogel–transducer interface to improve acoustic coupling and minimize interfacial air gaps. The coupling layer had negligible thickness and was excluded from the acoustic propagation distance. Ultrasonic waves propagated once through each specimen along the thickness direction, and the transmitted waveforms were recorded under identical excitation and acquisition conditions at each frequency. Assuming exponential decay of the ultrasonic signal amplitude with propagation distance, we calculated the attenuation coefficient as

$$\alpha = \frac{ln\, y_1 - ln\, y_2}{x} \tag{2}$$

where $y_1$ and $y_2$ are the transmitted signal amplitudes for the 4- and 5-mm-thick specimens, respectively, and $x$ is the difference in propagation distance, which was 1 mm. The resulting attenuation coefficient was expressed in Np $mm^{-1}$.

## Split-Hopkinson pressure bar (SHPB) testing

High-strain-rate compression tests were conducted utilizing an SHPB system, which consists of a striking chamber, a striker bar, an incident bar, a transmission bar, two strain gauges, and a data acquisition system. All tested specimens were fabricated with a diameter of 8 mm and a thickness of 2 mm.

### Drop-weight impact tests

The back surface of each hydrogel specimen (dimensions: 25 mm × 12 mm × 1 mm) was secured to the loading surface of a force sensor, ensuring close contact at the interface. The impactor (mass of 0.27 kg) was released freely from different preset heights to strike the center of the specimen perpendicular to its surface. Force–time curves were recorded during impact using the force sensor positioned behind the specimen.

### Drop-weight puncture testing

Dynamic drop-weight puncture tests were performed using an Instron 9250HV drop tower. An impact system with a total mass of 19.3 kg (including a force sensor-integrated impactor and counterweights) equipped with a 25.4-mm-diameter tup was used to strike the specimens (dimensions: 100 mm × 100 mm × 1 mm). Prior to the test, the drop height (distance between the bottom surface of the impactor and the top surface of the specimen) was adjusted to 700 mm. Dynamic load data during the impact process were recorded in real time by the built-in force sensor to generate the force-displacement response curves of the damping materials.

### High-velocity projectile impact tests

An aluminum projectile with a diameter of 8 mm and a mass of 0.7 g was launched using a pneumatic gun. Its initial velocity was measured using a laser velocimeter positioned at the gun muzzle. Hydrogel specimens were clamped to a steel frame, leaving a circular impact area 30 mm in diameter exposed. A high-speed camera was used to capture the projectile–hydrogel interaction and specimen deformation during impact.

# Author contributions

Y.L., Y.F., Z.H. and S.Q. conceived the concept. Y.L., Y.F. and Z.H. designed the experiments. Y.L., J.W., J.Z. and H.X. performed the experiments and processed the data. Y.L., Y.F. and G.N. analyzed and interpreted the results. Y.L. and Y.F. drafted the manuscript. All authors contributed to the writing or editing of the manuscript. Y.F., Z.H., S.Q. and W.Y. supervised the research.

## Acknowledgments

This work was financially supported by the National Natural Science Foundation of China (Grant Nos. 12321002, 12302224, and 12402203) and the Fundamental Research Funds for the Central Universities (Grant No. 226202400128). We thank Liqun Tang and Ping Ni at South China University of Technology for technical assistance with the split Hopkinson pressure bar experiments. We thank Xinglong Gong, Duo Xu and Jianfeng Huang at the University of Science and Technology of China for technical assistance with the drop-weight impact and high-velocity projectile impact tests. We also thank Haoran Jin and Xu Gu at Zhejiang University for technical assistance with the ultrasonic attenuation measurements.

## Declaration of competing interest

The authors declare that they have no known competing financial interests or personal relationships that could have appeared to influence the work reported in this paper.

## Declaration of generative AI and AI-assisted technologies in the writing process

During the preparation of this work, the authors used ChatGPT to assist in drafting, revising, and editing the manuscript for clarity and precision of expression. After using this tool, the authors reviewed and edited the content as needed and took full responsibility for the content of the publication.